\documentclass[
 reprint,
 floatfix,
 amsmath,amssymb,
 aip,
 jcp,
]{revtex4-2}
\ifdefined\pdfminorversion\pdfminorversion=7\fi

\usepackage{graphicx}
\usepackage{bm}
\usepackage{hyperref}
\hypersetup{hidelinks}

\begin{document}

\title{Host cohesion controls nonlinear recoil in a polymeric medium}

\author{Jos\'e Rafael Bordin}
\affiliation{Departamento de F\'isica, Instituto de F\'isica e Matem\'atica, Universidade Federal de Pelotas, Pelotas, Brazil}
\affiliation{Fachbereich Physik, Universit\"at Konstanz, Konstanz, BW, Germany}

\author{Lukas D\H{o}rfelt}
\author{Matthias Fuchs}
\affiliation{Fachbereich Physik, Universit\"at Konstanz, Konstanz, BW, Germany}

\date{\today}

\begin{abstract}
Cohesive interactions reinforce local contacts in a polymeric host, but need not enhance its mechanical performance. Mechanical recovery reflects the competition between elastic storage and plastic relaxation of the driven deformation. We investigate this competition using Langevin-dynamics simulations of a purely repulsive probe driven through a dense short-chain polymer medium with tunable host cohesion. Both the recoil amplitude and the rapid release response vary nonmonotonically with force and reach their largest values at intermediate host cohesion. An effective crossover between predominantly elastic and plastic responses describes the measured rapid return over the resolved velocity range. Schematic mode-coupling theory, calibrated to the unforced density relaxation and probe motion, reproduces the turnover for three host states. It predicts a larger cohesion enhancement and a sharper loss of recovery at high force than the simulations. Collective correlations associate the largest recoil with enhanced local coupling in a comparatively homogeneous host whose density modes still relax. Stronger cohesion leads to persistent large-scale density heterogeneity and reduced recovery, despite stronger local correlations. During driving, the upstream shell continues to compact even on the descending recoil branch, while bulk-averaged static structure changes little. These findings reveal two complementary aspects of mechanical memory: stronger driving reduces the recoverable part of the local deformation, whereas host cohesion controls how this deformation couples to the collective organization and relaxation of the medium.
\end{abstract}

\maketitle

\section{Introduction}

A force-driven probe deforms the material through which it moves. In
active microrheology, the steady velocity under a constant force measures
the resistance that develops during motion
\cite{Squires2010,Waigh2016,Puertas2014}. This resistance includes the
effect of the distorted surroundings, but the force--velocity relation
does not reveal what happens to that distortion when driving ceases.
Switching off the force separates the loading and recovery stages.
As the driving force increases, the medium can initially store more
recoverable elastic deformation, both within and beyond the linear
response regime. At sufficiently large forces, however, plastic
rearrangements of the polymer host can limit the amount of deformation
that remains recoverable.
If the probe then moves backward after switching off the force,
the surrounding medium retains a directed mechanical response to
its earlier deformation.

The speed and displacement of the return give different information.
A rapid recoil can stop after a small displacement, whereas a weaker
return can accumulate over a longer time. Experiments following the
release of driven colloids have used this distinction to resolve
relaxation modes and test their dependence on the preceding drive
\cite{GomezSolano2014,GomezSolano2015,Ginot2022}. Increasing the
preceding drive can first enhance and then suppress the return
\cite{Vaidya2025}. In a separate protocol, part of the retained
deformation can do work against an applied load \cite{Ginot2025}.

Equilibrium fluctuations provide a reference for interpreting the
return. In passive microrheology, the probe mean-square displacement
(MSD) $\Delta_x(t)$ along the direction of forcing constrains its
linear mobility \cite{Kubo1957,Mason1995,Caspers2023}. For a weak force
pulse of duration $t_s$ applied to an initially stationary equilibrium
system, the mean displacement at $t>t_s$ is proportional to
$\Delta_x(t)-\Delta_x(t-t_s)$. A purely diffusive
MSD gives a constant mean displacement after switch-off. A subdiffusive
MSD can instead give a return within linear response. For a fixed
pulse duration, the amplitude of that return must still scale linearly
with force. A turnover in the recoil amplitude therefore tests a
specific consequence of a force-independent memory kernel.

Under sustained driving, the probe builds up an upstream accumulation
of particles and leaves a depleted wake
\cite{Squires2005,Nazockdast2016}. The relaxation of this anisotropic
structure can produce a backward force on the released probe
\cite{Zia2013}. Stronger forcing can increase the distortion while
shortening the time over which probe motion remains correlated with
the distorted medium. In mode-coupling theory (MCT), these effects
enter through the coupling of the tracer to density modes
\cite{Gazuz2009,Gazuz2013}. A time-dependent schematic formulation
predicts a recoil maximum from the competition between loading and
loss of memory \cite{Ditz2024}. Calibrating the schematic model
against quiescent density relaxation and probe motion before
calculating recoil lets us test how far that calibration carries
over to nonlinear driving and release.

In a polymeric medium, the interpretation also depends on how the
probe couples to the chains. Even without probe adhesion, tracer
size and chain dynamics affect the measured mobility
\cite{Cai2011,Karim2012,Kuhnhold2014,Kuhnhold2015,Ge2018}. Inferring
bulk moduli from probe motion requires assumptions about this coupling
and the validity of a continuum description
\cite{Levine2000,Squires2008}. Local rearrangements can be missed by a
spatially averaged measurement \cite{Khan2019}. Generalized Langevin
descriptions of tracers in polymer networks also distinguish the
contributions of local interactions and polymer relaxation to the
tracer memory \cite{Milster2024}.

Probe affinity and cohesion within the host change different
interactions. Affinity modifies the contacts at the probe surface and
can change both diffusion and resistance during driving
\cite{Lai2007,Nogueira2020,Huang2020}. Changing the strength of
monomer interactions at a fixed probe surface alters packing and can
produce long-lived density organization
\cite{Puertas2002,Pham2002,Lu2008}. In associative polymer models,
stress relaxation depends on how contacts rearrange and transmit
stress through the surrounding chains \cite{Jiang2020,Meng2016}.
Stronger host contacts may support larger restoring forces, but
they may also slow the rearrangements that allow the probe to return.
The dependence of recovery on cohesion is thus a separate question
from the dependence of steady drag on the same interactions.

Here we use a purely repulsive probe in a dense medium of short
polymer chains. We vary the strength of the host interactions
at fixed density, chain length, and probe surface, and apply
force pulses of a common duration. We measure the early recoil speed
and the displacement recovered over a finite window. The quiescent MSD
sets the linear-response benchmark, and schematic MCT provides a
prediction for the displacement beyond that regime. Collective density
relaxation and the structure around the moving probe help explain why
the largest recovery occurs at
intermediate cohesion, and why the recoil decreases at strong
driving even as the upstream shell continues to compact.

\section{Model and methodology}
\label{sec:methods}

\subsection{Polymeric medium and interactions}

Coarse-grained Langevin-dynamics simulations are performed with
\textsc{ESPResSo} 4.2 \cite{Weik2019}. Reduced Lennard--Jones (LJ) units are
used throughout: the monomer diameter is $\sigma=1$, the reference energy is
$\varepsilon_0=1$, the particle mass is $m=1$, and
$\tau=\sigma\sqrt{m/\varepsilon_0}$ is the time unit. The system is
thermostatted at $k_{\mathrm B}T=1.0\varepsilon_0$ with Langevin friction
$\gamma=100\,m/\tau$. The associated inertial relaxation time
$m/\gamma=0.01\tau$ is far shorter than the response times analyzed below,
    placing the measured dynamics in the strongly damped regime used in the
theoretical comparison \cite{Ditz2024}. The equations of motion are integrated
with time step $\Delta t=0.01\tau$ and a Verlet-list skin of $0.4\sigma$.

The medium contains $N=8500$ monomers organized into 1700 linear chains of
$M=5$ beads. Consecutive monomers are connected by the harmonic potential
\begin{equation}
U_{\mathrm{bond}}(r)=\frac{k}{2}(r-r_0)^2,
\end{equation}
with $k=30\varepsilon_0/\sigma^2$ and $r_0=2^{1/6}\sigma$. The box dimensions
are $L_x=100\sigma$ and $L_y=L_z=10\sigma$, with periodic boundary conditions
in all directions. The monomer number density is
$\rho=0.85\sigma^{-3}$, corresponding to a nominal volume fraction
$\phi=\pi\rho\sigma^3/6\simeq0.445$.

For the repulsive reference system ($\epsilon=0$), nonbonded monomers interact
through the Weeks--Chandler--Andersen potential \cite{Weeks1971},
\begin{equation}
U_{\mathrm{WCA}}(r)=
\begin{cases}
4\varepsilon_0\left[(\sigma/r)^{12}-(\sigma/r)^6\right]
+\varepsilon_0, & r\leq2^{1/6}\sigma,\\
0, & r>2^{1/6}\sigma.
\end{cases}
\end{equation}
For attractive systems, monomer pairs interact through the potential-shifted
LJ form
\begin{equation}
\begin{split}
u_{\mathrm{LJ}}(r)&=4\epsilon\left[(\sigma/r)^{12}-(\sigma/r)^6\right],\\
U_{\mathrm{LJ}}(r)&=
\begin{cases}
u_{\mathrm{LJ}}(r)-u_{\mathrm{LJ}}(r_c), & r\leq r_c,\\
0, & r>r_c,
\end{cases}
\end{split}
\end{equation}
where $r_c=1.5\sigma$ and $\epsilon/\varepsilon_0=1$, 2, 3, 4, or 5. Bonded pairs
also experience the corresponding nonbonded potential.

In this parametrization, $\epsilon$ multiplies the full LJ potential:
increasing $\epsilon$ both deepens the attractive well and steepens the
repulsive branch. It is therefore a cohesive interaction-strength parameter,
rather than an independent variation of attraction at a strictly fixed
repulsive core. The $\epsilon=0$ label denotes the WCA reference specified
above, not the absence of excluded-volume interactions. We refer to this WCA-to-cohesive-LJ series as increasing host cohesion.

The spherical probe has diameter $\sigma_{\mathrm c}=\sigma$ and mass
$m_{\mathrm c}=m$. Probe--monomer interactions remain purely repulsive for
every $\epsilon$ and are described by the WCA potential with energy scale
$\varepsilon_0$. Initial overlaps are removed by a capped-LJ preparation: the
force cap is increased from 20 to 200 in steps of 20, with 1000 integration
steps at each value. Unless otherwise specified, waiting times below are
measured from the removal of this force cap. The different simulation campaigns
use the same model and thermodynamic parameters but distinct unforced waiting
times, which are stated explicitly below.

\subsection{Force pulse and recoil observables}
\label{sec:driving}

The probe is driven along the long box axis by
$\bm F_{\mathrm{ext}}=(F,0,0)$. The broad recoil campaign uses an unforced
preparation of $10^6$ integration steps, or $10^4\tau$, followed by a constant
force for $t_s=1000\tau$ and a recoil interval of $1000\tau$.
The force range is $F\sigma/(k_{\mathrm B}T)=0.1$--200, and the campaign
contains 2000 independent realizations per state. Stored probe positions are
separated by $10\tau$. Taking force removal as $s=0$, we define
\begin{equation}
\delta x(s)=x(t_s+s)-x(t_s),
\qquad
A=-\min_{0<s\leq1000\tau}\delta x(s).
\label{eq:amplitude}
\end{equation}
Thus $A$ is a finite-window displacement, rather than an extrapolated
asymptotic recovery. The steady driven velocity $v_{ss}$ is averaged over
the final 20\% of the force-on interval.

We characterize rapid recovery through the post-release speed
$r=|v(\delta t)|$, analyzed separately from $A$. The early release rate and
the finite-window displacement weight different parts of the response.
Observable definitions and uncertainty estimates are detailed in
the SM; their ratio is not used to infer a unique relaxation time.

The auxiliary structural measurements span all six host states at
$F\sigma/(k_{\mathrm B}T)=0.5$, 10, 40, 100, and 200. For each condition,
five independent seeds provide a recorded $1000\tau$ unforced baseline
and $1000\tau$ each of driving and recoil. In the added $\epsilon=2$ and 4
runs, the baseline starts $1000\tau$ after force cap removal. The
complete driven trajectories used for the linear-response comparison
are for $\epsilon=0$, 1, 3, and 5, with probe positions stored every
$1\tau$. The auxiliary forces sample weak driving, the vicinity of the
intermediate-cohesion recoil maximum, and its descending branch.

\subsection{Quiescent benchmark and host observables}

Independent zero-force trajectories, prepared for $10000\tau$ and recorded
for $100000\tau$ for each of five seeds, determine the one-dimensional
probe MSD $\Delta_x(t)=\langle[x(t)-x(0)]^2\rangle_0$ for $\epsilon=0$,
1, 3, and 5. For an initially
stationary equilibrium system, linear response to the force pulse gives
\cite{Kubo1957,Caspers2023,Ditz2024}
\begin{equation}
\begin{split}
\langle x(t)-x(0)\rangle_{\mathrm{LRT}}&=\frac{F}{2k_{\mathrm B}T}\\
&\quad\times
\begin{cases}
\Delta_x(t),&0\leq t\leq t_s,\\
\Delta_x(t)-\Delta_x(t-t_s),&t>t_s,
\end{cases}
\end{split}
\label{eq:lrt}
\end{equation}
or, after release,
\begin{equation}
\delta x_{\mathrm{LRT}}(s)=\frac{F}{2k_{\mathrm B}T}
\left[\Delta_x(t_s+s)-\Delta_x(t_s)-\Delta_x(s)\right].
\label{eq:lrt-recoil}
\end{equation}
The seed-level MSDs are used without a diffusion approximation or fitted
response parameter. The quiescent and auxiliary driven protocols have
different recorded baselines and time-origin ensembles; the prediction is
therefore an independently measured quiescent benchmark rather than a
strictly state-matched response measurement. Independently of that
limitation, a fixed kernel requires the entire trajectory to scale with $F$.

Collective relaxation is measured for all six states through monomer-density
modes and the coherent intermediate scattering function,
\begin{equation}
\begin{split}
\rho_{\bm q}(t)&=\sum_{j=1}^{N}e^{i\bm q\cdot\bm r_j(t)},\\
F(q,t)&=\frac{1}{N}\langle\rho_{\bm q}(t_0+t)
\rho_{\bm q}^{*}(t_0)\rangle_{t_0},\qquad
\phi_q(t)=\frac{F(q,t)}{S(q)}.
\end{split}
\label{eq:isf}
\end{equation}
The same reciprocal vectors are used across seeds and cohesion states.
In particular, the smallest modes are longitudinal modes of the elongated
box, with $q_{\min}\sigma=0.0628$, rather than isotropic shell averages.
Ensemble normalization and jackknife uncertainties are detailed in the SM.

The auxiliary campaign also measures bulk static structure and the front
and back hemispheres of the probe--monomer distribution,
$g_{\mathrm{tr}}^{\mathrm{front,back}}(r)$. With a fixed shell radius
$r_s=1.5\sigma$, the shell populations and their imbalance are
\begin{equation}
\begin{split}
N_{\mathrm f,\mathrm b}&=2\pi\rho\int_0^{r_s}
r^2g_{\mathrm{tr}}^{\mathrm{front,back}}(r)\,dr,\\
A_{\mathrm{shell}}&=\frac{N_{\mathrm f}-N_{\mathrm b}}
{N_{\mathrm f}+N_{\mathrm b}}.
\end{split}
\label{eq:ashell}
\end{equation}
Here $2\pi$ is the solid angle of one hemisphere. Structural means and
standard errors are calculated over the five independent seeds, rather than
treating stored configurations as independent replicas. Peak extraction,
bulk observables, and the long-time probe analysis are specified in the SM.

\subsection{Schematic MCT comparison}
\label{sec:mct-methods}

The time-dependent schematic MCT formulation of Ref.~\onlinecite{Ditz2024}
couples a complex two-time tracer correlator to a bath-density
correlator, described by schematic $F_s$ and $F_{12}$ models,
respectively. Both bath and tracer dynamics are governed by
diffusive motion coupled to memory kernels that depend on the
corresponding density fluctuations. This leads to a self-consistent
set of non-Markovian dynamical equations capable of retaining the
memory of the driven deformation.

For $\epsilon=0$, 1, and 3, the bath parameters are calibrated
against the quiescent monomer correlator at $q\sigma=1.257$, and
the tracer coupling against the zero-force probe MSD.
The mean probe displacement is then obtained from a memory kernel
proportional to the bath correlator and the real part of the
tracer correlator, with a common vertex $\mu=2$.

This memory kernel encodes the competition between elastic storage
and plastic relaxation associated with the structural deformation
of the medium surrounding the driven probe. While the bath
correlator describes the collective relaxation of the host,
approximated by its quiescent dynamics, the tracer correlator
incorporates the force-dependent memory of the driven deformation.

Previous studies of nonlinear force--velocity relations have
primarily addressed the long-time balance between external drive
and friction \cite{Gruber2016,Senbil2019,Gruber2020}.
The present recoil protocol instead emphasizes the competition
between the buildup of recoverable elastic deformation and its
subsequent relaxation through plastic rearrangements.
The SM gives the equations, calibration parameters, time-resolved
recoil, and MCT--LRT comparison.

The LD--MCT comparison uses the force convention
$F=10F_{\mathrm{sch}}$ and the corresponding response units. Amplitudes
and their drive dependence are compared directly, whereas the early
release rates are analyzed separately within each method. Explicit chain
connectivity, contact lifetimes, and spatial density heterogeneity are
absent from this single-correlator closure. The schematic calculations
are restricted to the three calibrated states; the additional
$\epsilon=2$ and 4 runs are used to resolve the cohesion dependence in LD.

\section{Results and discussion}

\subsection{Nonmonotonic recovery and the breakdown of a fixed response}
\label{sec:recovery-results}

\begin{figure*}[htp!]
\centering
\includegraphics[width=0.98\textwidth]{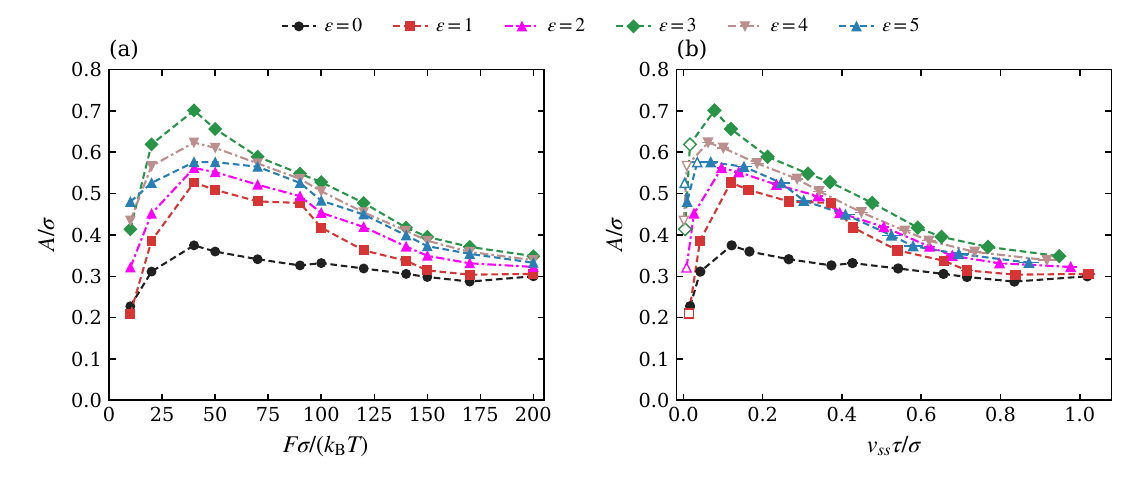}
\caption{Finite-window recoil amplitude from Langevin dynamics. (a) Amplitude
versus force; (b) the same amplitudes versus steady probe velocity, for
$F\geq10$. The legend identifies the six host cohesions.
Horizontal bars in (b) are trajectory
standard deviations of $v_{ss}$; open symbols identify
$v_{ss}/\sigma_{v_{ss}}<3$. Both axes are linear. Lines are guides to the
eye. Numerical amplitude estimation and uncertainty conventions are
described in the SM.}
\label{meanrecoil}
\end{figure*}

The recoil amplitude exhibits two nonmonotonicities
[Fig.~\ref{meanrecoil}]. At fixed host cohesion, recovery first grows and
then decreases with the applied force. Across the six host states,
the largest measured amplitude occurs at $\epsilon=3$, with smaller
maxima at both neighboring cohesions, $\epsilon=2$ and 4. Because the
probe--monomer interaction is purely repulsive and unchanged throughout,
the cohesion optimum originates in the host response rather than in
stronger adhesion to the probe.

The repulsive reference already displays a broad force turnover. Cohesion
therefore modifies a nonlinear recovery mechanism that is present without
host attraction, rather than creating recoil from an otherwise purely
viscous response. Weak cohesion raises the sampled maximum, which occurs
at $F\sigma/(k_{\mathrm B}T)=40$ for $\epsilon=1$. At that force, the
amplitude is $0.562\sigma$, $0.701\sigma$, and $0.624\sigma$ for
$\epsilon=2$, 3, and 4, respectively. Replotting the
amplitudes against the measured driven velocity preserves both the
turnover and the intermediate-cohesion enhancement
[Fig.~\ref{meanrecoil}(b)]. The ordering of maximum recovery consequently
cannot be explained by a cohesion-induced change of the force--velocity
relation alone. Cohesion changes how much of the deformation generated
during transport remains available after force cessation.

\begin{figure*}[htp!]
\centering
\includegraphics[width=0.98\textwidth]{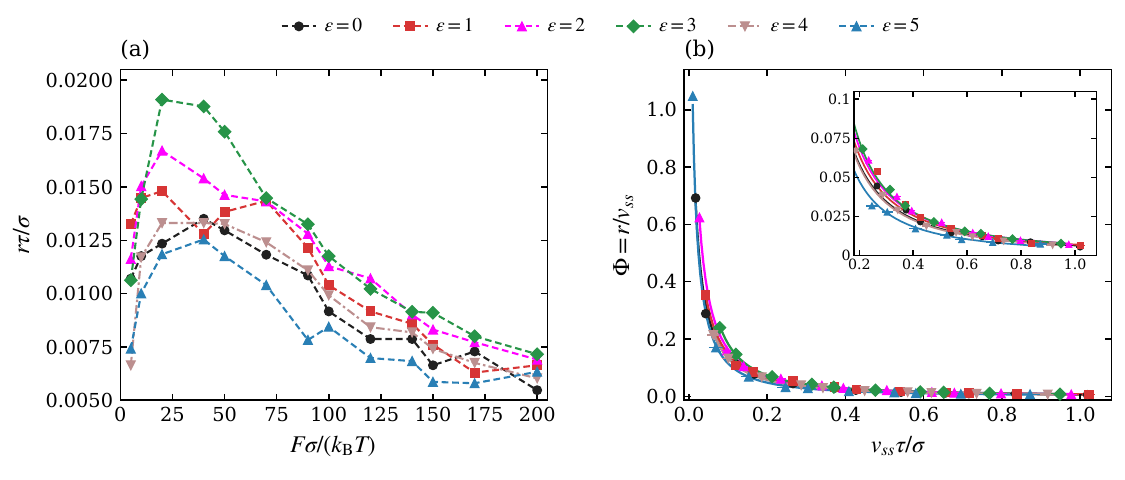}
\caption{Rapid LD response on linear axes. (a) Release speed
$r$ versus force for the 78 states with confirmed force coordinates
($F\geq5$). (b) Ratio
$\Phi=r/v_{ss}$ versus steady velocity for the 64 states with
$v_{ss}/\sigma_{v_{ss}}\geq3$. Solid curves follow
Eq.~\eqref{eq:crossover_phi}, fitted through the corresponding absolute
release speeds; the inset resolves the high-velocity tail on linear axes.
Colors and symbols are as in Fig.~\ref{meanrecoil}. Horizontal bars show
the trajectory standard deviations of $v_{ss}$. Fit and uncertainty
definitions are given in the SM. Dashed lines in (a) are guides to the eye.}
\label{recoil_velocity}
\end{figure*}

The rapid release response provides an independent view of this optimum
[Fig.~\ref{recoil_velocity}(a)]. Its backward rate also first
grows and then falls with force, reaching its largest value at
$\epsilon=3$. The common maximum across host states shows that the
intermediate-cohesion enhancement is already present in the early return;
it is not generated solely by a long recoil tail. The force of maximum
rate need not coincide with that of maximum displacement, because the
two observables weight different portions of the force-off trajectory.

The force turnover gives a particularly direct test of a quiescent
description. At fixed host state, switch-off time, and observation
window, Eq.~\eqref{eq:lrt-recoil} has the form
$\delta x_{\mathrm{LRT}}(s)=F\mathcal C(s)$, with $\mathcal C$ independent
of force. Its recoil amplitude must therefore be proportional to $F$.
Changing the shape or duration of an equilibrium memory kernel can
change the proportionality factor, but cannot produce a descending
amplitude branch. This constraint is stronger than identifying a backward
motion alone. For example, a purely diffusive MSD gives zero return in
Eq.~\eqref{eq:lrt-recoil}, whereas a concave power-law MSD
$\Delta_x(t)\propto t^\alpha$, $0<\alpha<1$, produces a negative
displacement even within linear response \cite{Caspers2023}. Equilibrium
slowing can thus generate recoil, but the measured loss of recovery with
increasing force requires a change in the driven response.

The complete auxiliary trajectories identify where that change becomes
visible (SM, Fig.~S1). The repulsive and weakly cohesive systems are
closest to the independently measured MSD prediction at low drive.
At higher forces, the driven displacement increasingly exceeds that
prediction, while the subsequent return remains small compared with the
distance traveled. The host states with stronger cohesion show larger
trajectory-level discrepancies. The quiescent benchmark and driven runs
use the distinct time-origin ensembles specified in Sec.~\ref{sec:methods}, so their
absolute difference includes that protocol dependence. The loss of
force proportionality, however, follows from the broad recoil series
itself. Together, the trajectories and turnover connect nonlinear
transport to a drive-dependent survival of recoverable memory
\cite{Winter2012,Harrer2012,Gazuz2013,Ditz2024}.

\subsection{Effective scales of the rapid return}
\label{sec:mct-results}

The steady velocity measures the rate at which the probe traverses its
local environment. Using it as the drive coordinate separates this loading
rate from the cohesion-dependent resistance encoded in $F(v_{ss})$.
The ratio of release speed to driven speed,
\begin{equation}
\Phi(v_{ss},\epsilon)=\frac{r(v_{ss},\epsilon)}{v_{ss}},
\label{eq:phi_def}
\end{equation}
exposes a similar rate dependence across the host states, with systematic
differences in magnitude [Fig.~\ref{recoil_velocity}(b)]. This motivates an
effective description of the rapid LD observable, rather than a universal
constitutive law for the complete recoil.

An organizing physical scale is the residence time of material in a
probe-centered deformation zone of width $a$,
\begin{equation}
t_{\mathrm{adv}}\sim a/v_{ss}.
\label{eq:tadv}
\end{equation}
Advection competing with local relaxation is a standard ingredient of active
microrheology \cite{Squires2005,Squires2010}. If a local perturbation relaxes
diffusively, $\tau_{\mathrm{rel}}(\xi)\sim\xi^2/\mathcal D_{\mathrm{rel}}$,
the distance relaxed during the residence time scales as
\begin{equation}
\xi_{\mathrm{rel}}\sim(\mathcal D_{\mathrm{rel}}t_{\mathrm{adv}})^{1/2}
\propto v_{ss}^{-1/2}.
\label{eq:xirel}
\end{equation}
This is a local $z=2$ scaling estimate \cite{HohenbergHalperin1977};
$\mathcal D_{\mathrm{rel}}$ is not identified with a measured bulk diffusion
coefficient. On the accessible pre-maximum branch, a minimal loading ansatz
is
\begin{equation}
r\propto \frac{v_{ss}\xi_{\mathrm{rel}}}{a}
\sim\left(\frac{\mathcal D_{\mathrm{rel}}}{a}v_{ss}\right)^{1/2}.
\label{eq:lowrate_scaling}
\end{equation}
Its scope is an intermediate-rate regime. In the strict weak-drive limit,
linear response instead requires the release response to be proportional
to the drive.

At strong driving, passage through the probe shell can weaken the
correlations that support backward motion \cite{Gazuz2013,Ditz2024}.
In terms of the peak and crossover speeds defined below, the descending
branch of the interpolation is
\begin{equation}
r\sim 2v_r^{*}\left(\frac{v_c}{v_{ss}}\right)^{1/2},
\qquad v_{ss}\gg v_c.
\label{eq:highrate_scaling}
\end{equation}
At strong driving, the resistance exerted by the host increases even as the
early backward response weakens. This suggests that the force sustained
during steady motion persists for less of the recoil interval as the probe
speed increases. One way to motivate the square-root scale in
Eq.~\eqref{eq:highrate_scaling} is the shorter time $a/v_{ss}$ available for
local rearrangements as the probe passes. If these rearrangements spread
diffusively, they extend over a distance of order
$(\mathcal D_{\mathrm{rel}}a/v_{ss})^{1/2}$. If the recoverable impulse per
unit thickness varies weakly with drive, an impulse proportional to this
distance would give $r\propto v_{ss}^{-1/2}$ for a fixed observation window.

Interpreting these two regimes as reflecting the competition between elastic loading and plastic relaxation, we propose a compact phenomenological interpolation with these branch slopes:
\begin{equation}
\frac{r}{v_r^{*}(\epsilon)}
=\frac{2u^{1/2}}{1+u},\qquad
u=\frac{v_{ss}}{v_c(\epsilon)}.
\label{eq:two_regime_recoil}
\end{equation}
Both velocities are reported in units of $\sigma/\tau$, equal here to
the one-component thermal speed $v_T=\sqrt{k_{\mathrm B}T/m}$.
The logarithmic slope $(1-u)/[2(1+u)]$ vanishes at $u=1$, so that
$v_r^{*}$ is the fitted maximum and $v_c$ the steady speed at that
maximum. At large $u$, this interpolation gives
$r^2 v_{ss}\to4(v_r^{*})^2v_c$. The right-hand side has units of
velocity cubed. Dividing it by $v_T^3$ gives a value between
$2.7\times10^{-5}$ and $6.0\times10^{-5}$ across the six fitted hosts.
The ratio plotted in Fig.~\ref{recoil_velocity}(b) is
\begin{equation}
\Phi=\frac{2v_r^{*}(\epsilon)}{v_c(\epsilon)}
\frac{u^{-1/2}}{1+u}.
\label{eq:crossover_phi}
\end{equation}
Its large-$u$ slope of $-3/2$ follows from dividing by $v_{ss}$.

In the driven steady state, $F-\gamma v_{ss}$ is the mean resistance
from the host, in addition to the bare Langevin drag. After release, bare
inertia relaxes over $m/\gamma=0.01\tau$ and by itself would make the
mean velocity approach zero from the forward direction. Backward motion
after this transient probes the restoring force exerted by the distorted
host. In the overdamped limit the mean backward speed is set by that
force divided by $\gamma$, at the time or over the window used to measure
it. This force balance gives a physical meaning to the speed scale, but
does not select the exponent in Eq.~\eqref{eq:two_regime_recoil}.

The fits minimize logarithmic residuals in $r$ at the measured $v_{ss}$;
64 states at $F\geq5$ satisfy $v_{ss}/\sigma_{v_{ss}}\geq3$. With opposite
slopes constrained to equal magnitude, a free exponent gives $0.537$
with an approximate interval of $0.495$--$0.579$. Allowing the two
magnitudes to vary independently improves the corrected Akaike score by
about 11 units relative to the fixed square-root fit with the same
cohesion-dependent scales (SM). The data thus favor a steeper decline than
rise in this family of fits. We use Eq.~\eqref{eq:two_regime_recoil} as a
compact reference for the six curves over the resolved range.

In this interpolation the fitted response scale rises from
$v_r^{*}\simeq0.0139\sigma/\tau$ in the repulsive medium to
$0.0216\sigma/\tau$ at $\epsilon=3$, with smaller values of
$0.0173\sigma/\tau$ and $0.0140\sigma/\tau$ at $\epsilon=2$ and 4.
It therefore recovers the cohesion optimum found independently in $A$.
With the branch slopes fixed, a common $v_c$ and cohesion-dependent
$v_r^{*}$ is favored after the parameter penalty (SM). Cohesion
dependence of $v_r^{*}$ is consequently better supported than a precise
separation of the six $v_c$ values. This distinction
matters physically: most of the cohesion effect is an enhancement or
suppression of the recoverable local response, rather than a uniform
rescaling of the rate axis by a bulk relaxation time.

For $\epsilon=3$ and 4, the resolved points mainly sample the descending
branch. Their fitted maxima and rate scales are conditional on the interpolation,
not independent measurements of a fully resolved speed turnover versus
$v_{ss}$. Likewise, $a/v_c$ can serve as an effective local crossover time
if a fixed $a$ is chosen, but is not a bulk Maxwell time. The collective
relaxation below changes much more strongly with cohesion than $v_c$.

\subsection{Quiescent calibration and nonlinear recoil in schematic MCT}

\begin{figure*}[tp]
\centering
\includegraphics[width=0.98\textwidth]{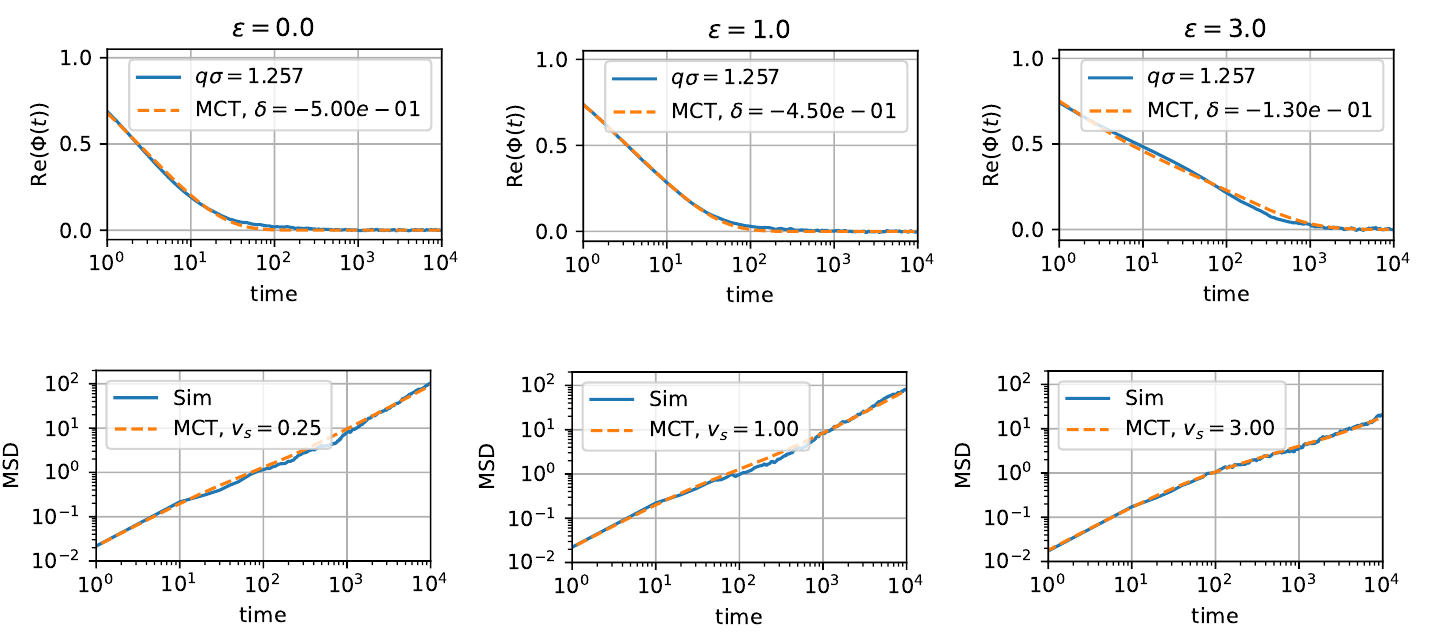}
\caption{Quiescent calibration of the schematic MCT model for
$\epsilon=0$, 1, and 3, from left to right. Top: the real part of the
normalized monomer-density correlator at $q\sigma=1.257$ in LD (solid
blue) and its schematic $F_{12}$ fit (dashed orange), with separation
parameter $\delta$. Bottom: the zero-force probe MSD in LD and schematic
MCT, with tracer coupling $v_s$. The fitted bath and tracer parameters
are held fixed when calculating the force-pulse response.}
\label{fig:mct-calibration}
\end{figure*}

Figure~\ref{fig:mct-calibration} shows the two quiescent observables used
to calibrate the schematic model. For each of $\epsilon=0$, 1, and 3, the
$F_{12}$ bath correlator follows the decay of the LD density mode at
$q\sigma=1.257$. The zero-force probe MSD then constrains the tracer
coupling $v_s$. The same memory description captures the slower
collective decay and reduced tracer mobility as cohesion increases over
these three states. All three fitted separation parameters lie on the
liquid side of the schematic transition. The fit thus supports using
the schematic equations to model viscoelastic memory in these polymer
fluids, without assigning them a distance from a physical glass
transition.

We use these quiescent couplings in the force-pulse calculation, with
the force convention in Sec.~\ref{sec:mct-methods}. The displacement
memory $m_z(t,u)=\mu\phi_{\mathrm b}(t-u)\operatorname{Re}\phi_{\mathrm s}(t,u)$
contains the bath decay and the driven two-time tracer correlator
\cite{Gazuz2013,Ditz2024}. For $t>t_s$, splitting the memory integral
at force removal gives
\begin{equation*}
\begin{aligned}
\tau_s\dot z(t)+\int_{t_s}^{t}m_z(t,u)\dot z(u)\,du
&=-\int_{0}^{t_s}m_z(t,u)\dot z(u)\,du .
\end{aligned}
\end{equation*}
Motion before release thus continues to act on the probe through the
memory integral after the external force has vanished. In this
first-order equation, the return needs no inertial term. The bath
factor retains its quiescent calibration while the force changes the
tracer correlations that couple earlier motion to the return.

\begin{figure*}[tp]
\centering
\includegraphics[width=0.98\textwidth]{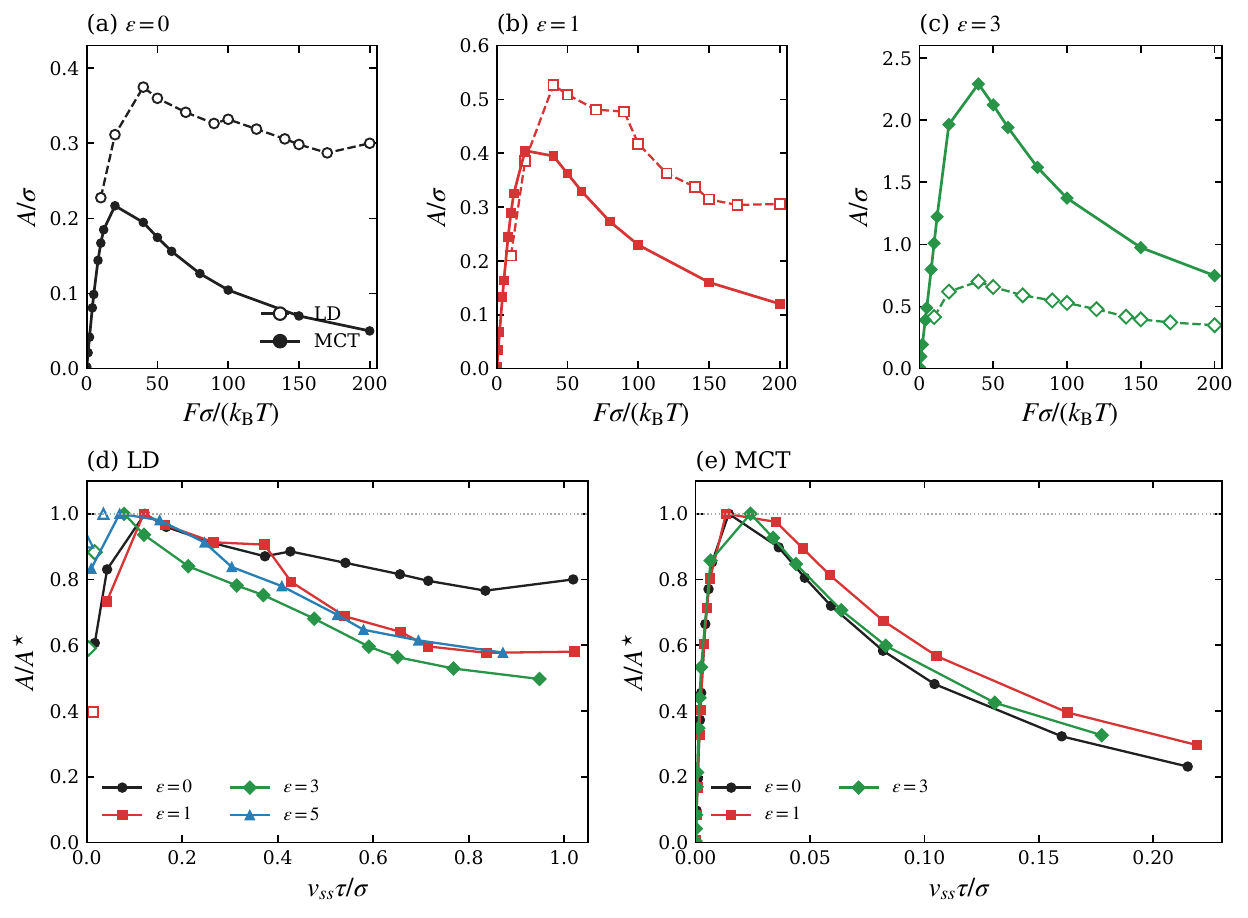}
\caption{Qualitative LD--MCT comparison on linear axes. (a)--(c) Amplitudes
versus force for $\epsilon=0$, 1, and 3: open symbols and dashed lines are
LD; filled symbols and solid lines are MCT. (d) LD and (e) MCT amplitudes
divided by their own sampled maximum $A^{\star}(\epsilon)$, versus unscaled
steady velocity. Open symbols in (d) mark poorly resolved LD velocities.
The different axis ranges preserve absolute amplitude and rate differences.
Panel (d) shows the reference LD series ($\epsilon=0$, 1, 3, and 5)
from Fig.~\ref{meanrecoil}.
Lines are guides to the eye. The SM describes numerical amplitude
estimation and sensitivity to peak normalization.}
\label{fig:mct-comparison}
\end{figure*}

MCT predicts a force-induced recoil maximum for $\epsilon=0$, 1, and 3
[Figs.~\ref{fig:mct-comparison}(a)--(c)], reproducing the competition
between increased loading and reduced memory at strong drive.
Its sampled maximum is below the LD maximum for $\epsilon=0$ and 1,
but substantially larger at $\epsilon=3$.
Thus, both methods predict enhanced maximum recovery between the
repulsive and intermediately cohesive hosts, although this enhancement
is considerably stronger in the schematic calculation.

The shape of the descending branch further identifies the difference.
At high force, MCT loses a larger fraction of its maximum amplitude,
whereas LD retains a broader recovery, particularly in the repulsive
reference. The hard-sphere comparison of Ref.~\onlinecite{Ditz2024}
also found stronger suppression in the schematic theory. The persistence
of this discrepancy in the cohesive polymer host indicates that matching
unforced relaxation does not fix the driven loss of memory. The
single-correlator representation couples motion to an averaged density
history; the simulated host can rearrange through spatially distinct
local environments. The comparison therefore supports the memory
competition while locating its quantitative limitation in the
description of the driven state. Chain connectivity, spatial
heterogeneity, and the distribution of local constraints can all
contribute to that limitation.

Vertical normalization exposes the remaining shape differences without
removing the velocity scale [Figs.~\ref{fig:mct-comparison}(d) and (e)].
The MCT maxima occupy a relatively similar velocity range, while LD
retains broader and cohesion-dependent descending branches. Additional
normalization by the peak velocity produces a closer approximate MCT
overlap, with a sensitivity to how the discrete peaks are interpolated
(SM). 

The time-resolved MCT trajectories provide a second way to distinguish
the observables (SM, Figs.~S5 and S6). For $\epsilon=0$ and 1, the recoil
approaches a nearly constant value over the displayed interval. For
$\epsilon=3$, several larger-amplitude trajectories continue to accumulate
backward displacement through much of that interval. Enhanced recovery
therefore includes a more extended return, rather than simply a
proportional increase of the initial rate. The weakest displayed forces
remain closest to linear response, while stronger forces change both
the force-on trajectory and the subsequent recovery.

This distinction follows already for a monotonic return represented as
$\delta x(s)=-\sum_i A_i(1-e^{-s/\tau_i})$, with $A_i>0$. The displacement
recovered within a window $T$ and the ideal initial rate are
\begin{equation}
\begin{split}
A(T)&=\sum_i A_i(1-e^{-T/\tau_i}),\\
r(0^+)&=\sum_i A_i/\tau_i.
\end{split}
\label{eq:mode-weights}
\end{equation}
Long-lived modes can contribute appreciably to the eventual displacement
while carrying little weight in the initial rate. Conversely, a rapid
mode can dominate the initial return without producing a large total
recovery. Mode-resolved recoil studies establish the relevance of this
distinction \cite{Ginot2022,Caspers2023}, and molecular simulations of
polymer networks show how interaction and polymer-relaxation processes
enter tracer memory \cite{Milster2024}. Equation~\eqref{eq:mode-weights}
illustrates the weighting; it is not a fitted spectrum or an assignment
of an extraction window to the release rates. The SM gives the
corresponding finite-difference expression. We retain the temporal
conventions of each calculation and do not match an absolute relaxation
time between LD and MCT.

\subsection{Host organization, local deformation, and the cohesion optimum}
\label{sec:host-results}

The recoil optimum cannot be inferred from quiescent probe mobility
alone. In the long zero-force trajectories (SM, Fig.~S2), the
$\epsilon=0$, 1, and 3 MSDs approach slopes compatible with diffusion
within the seed variation, whereas $\epsilon=5$ remains subdiffusive
over the reliable window. Yet the most cohesive host initially allows
larger probe excursions than $\epsilon=3$; their ensemble MSDs cross
near $10^3\tau$ as the $\epsilon=5$ growth slows. Cohesion changes
short-time exploration and continued transport differently. A smaller
late-time mobility therefore neither determines the early mechanical
coupling nor guarantees a larger return after a nonlinear drive.

\begin{figure*}[htp!]
\centering
\includegraphics[width=0.98\textwidth]{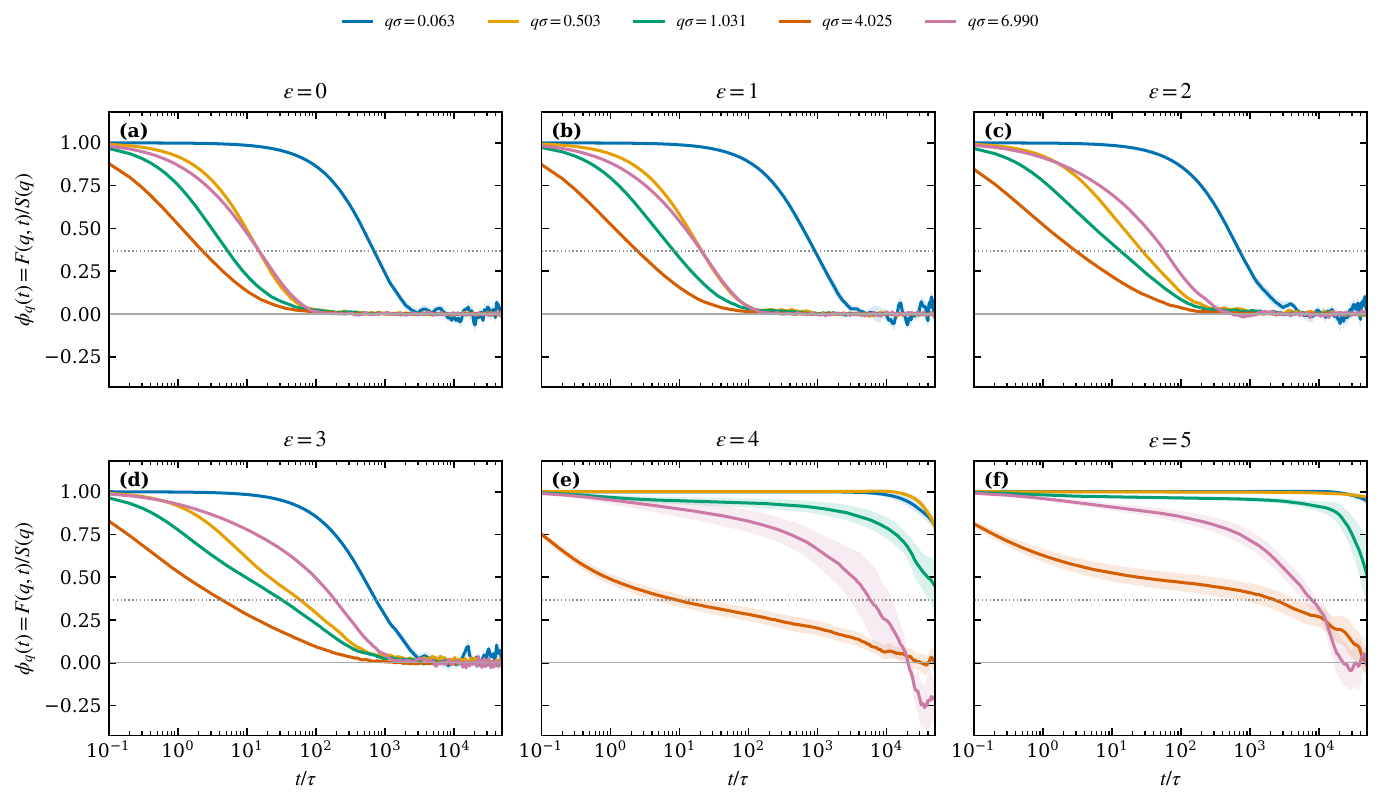}
\caption{Normalized coherent host-density correlators for
(a)--(f) $\epsilon=0$ through 5, in increasing order. The same reciprocal vectors are
used in every panel. Curves and bands are ensemble means and jackknife
standard errors over five seeds. The horizontal dotted line marks $e^{-1}$.
The smallest wave vectors are longitudinal modes of the elongated box,
rather than isotropic shell averages.}
\label{collective_isf}
\end{figure*}

Collective density correlations reveal a separation of length scales
[Fig.~\ref{collective_isf}]. All displayed modes decay within the
observation window for $\epsilon\leq3$. Near the structural peak
($q\sigma\simeq6.99$), the time to reach $e^{-1}$ increases from
about $58\tau$ at $\epsilon=2$ to $188\tau$ at $\epsilon=3$. The
largest recoil thus occurs in a host with slower local relaxation
but still-decaying long-wavelength correlations.

Persistent longitudinal correlations first appear between
$\epsilon=3$ and 4 over the common observation window. At $\epsilon=4$,
the two smallest displayed $q$ modes retain about $80\%$ of their initial
correlation at $5\times10^4\tau$. The lowest-$q$ static amplitude rises
from about $6.8$ to $42$ between the early and late blocks, while the
potential energy falls and the longitudinal density contrast grows
in all five seeds (SM). At $\epsilon=5$, the two modes still give
$\phi_q\simeq0.93$ and $0.95$ at $1.71\times10^5\tau$ in the extended
analysis. The slow modes at these cohesions accompany continuing
structural evolution in the elongated box, so their persistence over
the sampled times does not locate an equilibrium transition.

\begin{figure*}[htp!]
\centering
\includegraphics[width=0.8\textwidth]{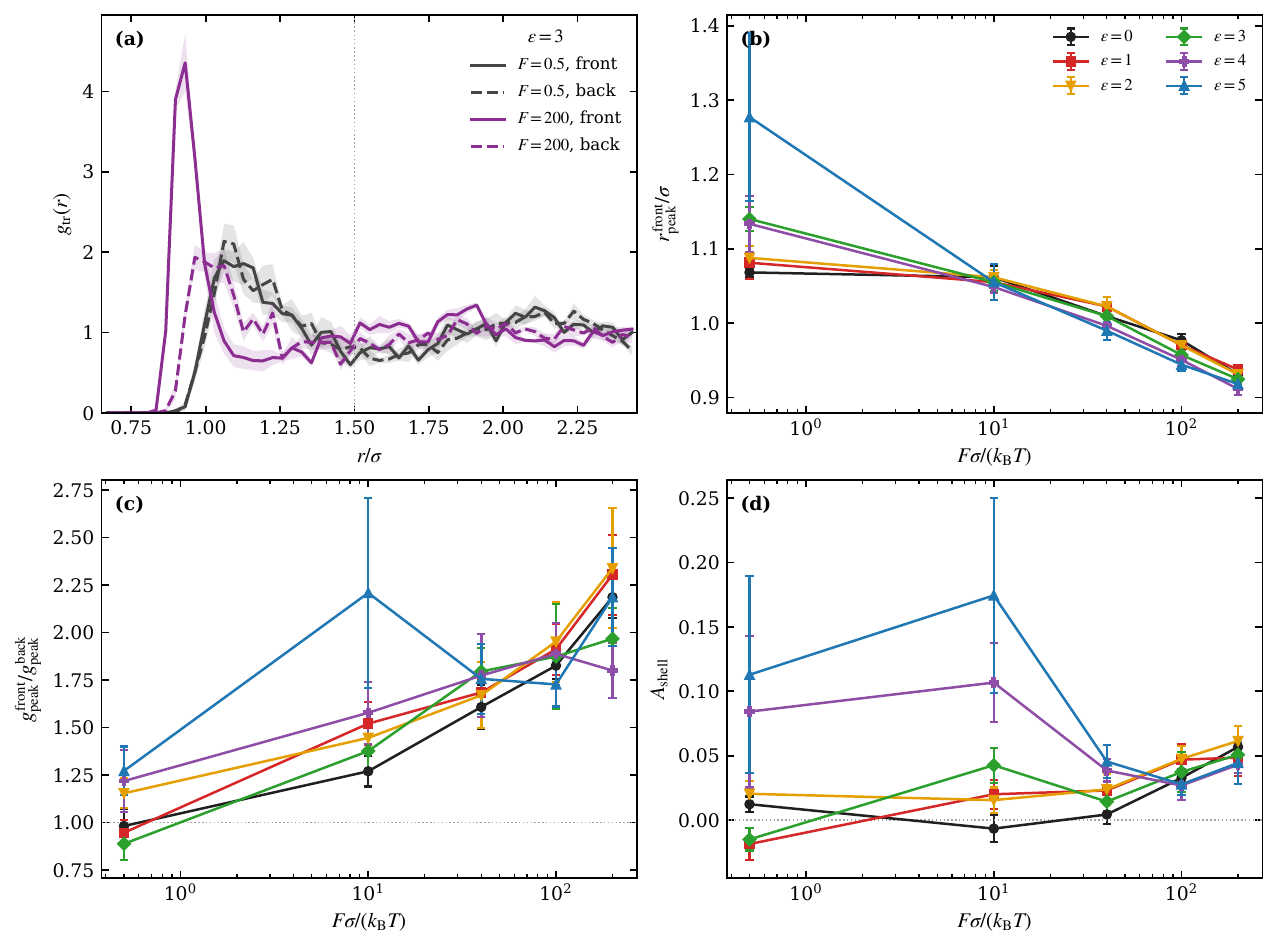}
\caption{Near-probe structure during driving. (a) Front (solid) and back
(dashed) probe--monomer distributions at $\epsilon=3$ for $F=0.5$ and 200;
the dotted line marks $r_s=1.5\sigma$. (b) Front-peak position,
(c) ratio of front and back peak heights calculated separately for each
seed, and (d) integrated shell anisotropy from Eq.~\eqref{eq:ashell},
for the six host cohesions in the legend.
Bands and bars are standard errors over five seeds.}
\label{localstructure}
\end{figure*}

The bulk static measurements supply the spatial counterpart of this
dynamical contrast (SM, Fig.~S3). From $\epsilon=2$ to 4, interchain
coordination and chain dimensions increase across the recoil maximum,
and the first interchain pair peak grows. The low-$q$ signal, however,
increases markedly between $\epsilon=3$ and 4. Strong cohesion thus
changes the distribution of the surrounding material as well as its
local contacts.
Because $\epsilon$ scales the full LJ interaction, these changes include
the effects of a deeper attractive well and a steeper repulsive branch.

This comparison suggests why a stronger host need not provide a larger
recoverable response. Increasing cohesion first reinforces local
constraints in a comparatively uniform environment. At $\epsilon=3$,
those constraints persist longer, but the collective modes still relax,
and both the accumulated and rapid recovery are enhanced. At
$\epsilon=4$ and 5, stronger local correlations coexist with
persistent density heterogeneity and smaller recoil. Spatial variations in
density change the environments sampled by the probe. The smaller
recoil under the present preparation is consistent with a less effective
coupling of the locally loaded region to the surrounding host. At weak
forcing, the evolving density organization makes preparation dependence
a possibility; the present force scan does not measure its size. The
distinction between stronger contacts and more effective stress-bearing organization
also underlies the different relaxation mechanisms of attractive
particulate media and transient polymer networks
\cite{Puertas2002,Pham2002,Lu2008,Jiang2020,Meng2016}.

The driven probe-centered structure then tests how this background
participates in the force turnover [Fig.~\ref{localstructure}]. The
auxiliary forces span weak driving, the vicinity of the
intermediate-cohesion maximum, and its descending branch. The front peak
moves inward with force for all six hosts, consistent with increasing
compression ahead of the driven probe \cite{Squires2005,Nazockdast2016}.
At $F=40$ it lies closer to the tracer at $\epsilon=4$ than at
$\epsilon=3$, even though the recoil amplitude is smaller. Along the
force scan, the front peak continues to move inward beyond the recoil
maximum.

At the highest forces the integrated shell imbalance is small across
the six hosts, even as the front and back peak heights differ. The
compression thus mainly redistributes monomers radially within the first
layer. These observables
characterize the geometry under driving. They do not directly measure
an elastic energy: the interaction force weights the angular
distribution by the potential gradient, and recovery additionally
depends on how that distribution evolves after release. A large
near-contact peak can sustain strong driven resistance while yielding
little backward displacement if the distorted configuration rearranges
instead of preserving a restoring memory. This is the physical
separation captured by the force-dependent memory in MCT and by the
descending branch of the effective LD response
\cite{Zia2013,Ditz2024}.

Bulk-averaged chain dimensions and interchain coordination change little
across the sampled forces within the driven window (SM). The strong
local deformation therefore occurs without a detectable transformation
of these global static observables. A single probe distorts a small
part of the host, and its boundary layer can dominate the local force
while contributing little to a bath-wide average. This separation of
local response and global structure is central to microscopic microrheology
\cite{Levine2000,Squires2008,Ge2018} and to transient microstructural
memory \cite{Zia2013}. In the present short-chain system, the relevant
response is consequently the rearrangement of cohesive local
environments and collective density modes, without invoking an
entanglement-controlled elastic plateau.

\section{Conclusions}

A nonadhesive probe driven through a cohesive short-chain polymer medium
exhibits maximum recovery at intermediate host cohesion and intermediate
forcing. The host interaction controls this optimum even though the
probe surface is unchanged. Recoil therefore measures more than the
resistance to sustained transport: it selects the part of the local
deformation that remains coupled to a restoring response after the
external force is removed. The nonmonotonic response reflects the competition between
elastic storage and plastic relaxation of the driven deformation.
Stronger forcing does not necessarily produce greater recoverable
deformation, while stronger cohesion does not necessarily improve
the ability of the host to transmit a restoring response.

An effective crossover describes the rapid LD response over the
resolved velocities, with a maximum in its fitted magnitude at
intermediate cohesion. The force turnover rules out a fixed quiescent
response kernel. Using the quiescent calibration, schematic MCT
reproduces the force turnover for three host states. Its larger cohesion
enhancement and sharper decline at high force show how sensitively the
recovery depends on the description of driven memory. The time-resolved
comparison also shows how extended recovery can increase the total
displacement without a proportional increase in the early return rate.

Collective relaxation and local structure place the largest measured
recoil at $\epsilon=3$, where local relaxation has slowed but the
measured density modes still decay. At $\epsilon=4$ and 5, the host
develops persistent long-wavelength density correlations and
the recoil is smaller. Stronger forcing compacts the upstream shell even
as recoil decreases. The shape of that shell during driving therefore
does not suffice to predict how much displacement the host will return. The largest recoil therefore appears to be associated with the
crossover from a comparatively homogeneous, dynamically relaxing
medium to a host characterized by persistent density heterogeneity,
rather than simply with the strengthening of local cohesive contacts.

\section*{Supplementary Material}

See the supplementary material for the full driven trajectories and
linear-response benchmark, long-time probe dynamics, bulk structural
estimators, rapid-response fits and model comparisons, schematic MCT
equations and calibration, time-resolved MCT recoil, normalization tests,
and numerical analysis.

\section*{Acknowledgments}
J.R.B. acknowledges the Coordination for the Improvement of Higher Education Personnel (CAPES - Finance Code 001) and the Alexander von Humboldt Foundation for financial support through a research fellowship at the University of Konstanz. L.D. and M.F. acknowledge support by the Deutsche Forschungsgemeinschaft (DFG; German Research Foundation) via SFB 1432 (Project No. 425217212) through project C07. The authors gratefully acknowledge the computational resources provided by the Scientific Compute Cluster (SCCKN) at the University of Konstanz, Germany. J.R.B. is especially grateful to the colleagues from the Department of Physics for their warm hospitality, continuous support, and for making his research stay at the University of Konstanz such a rewarding scientific and personal experience.

\bibliography{references}

\end{document}